\documentclass[5p,times]{elsarticle}
\usepackage[T1]{fontenc}
\usepackage{lmodern}
\usepackage[utf8]{inputenc}
\usepackage{amsmath,amssymb}
\usepackage{booktabs}
\usepackage{multirow}
\usepackage{graphicx}
\usepackage{xcolor}
\usepackage{enumitem}
\usepackage[hidelinks]{hyperref}
\usepackage{url}

\makeatletter
\def\ps@pprintTitle{\let\@oddhead\@empty\let\@evenhead\@empty\def\@oddfoot{\hfil\thepage\hfil}\let\@evenfoot\@oddfoot}
\makeatother

\newcommand{\keel}{\textsc{Keel}}

\begin{document}

\begin{frontmatter}

\title{Harness engineering as a capacity substitute for small language models on commodity hardware}

\author[a]{Abd\"ussamet S\"okel\corref{cor1}}
\ead{samet.soekel@yandex.com}
\cortext[cor1]{Corresponding author. Postal address: Industrial Engineering Department, Eskisehir Osmangazi University, Turkey.}
\affiliation[a]{organization={Industrial Engineering Department, Eskisehir Osmangazi University},
            country={Turkey}}

\begin{abstract}
\small
Agent performance increasingly depends on the harness that surrounds a language model, and a recent influential position holds that hand-designed harness presets are a crutch for weak models that strong models will outgrow. Many organisations, however, must run small language models locally, on commodity CPUs, against proprietary data whose schema and semantics no pretrained model has seen. We argue that in this regime the crutch is the point: harness engineering is a deliberate capacity substitute that moves every decision with a deterministic specification out of the model and into inspectable software. We formalise a harness as a context function, an action interface, a control policy and an acceptance function, and define the model's residual role as the decisions that remain stochastic under the harness. Building on this view we propose \keel{}, a six-layer reference architecture for small-model data agents---semantic context, typed intent compilation with text-anchored entity linking, deterministic temporal grounding, coverage contracts, budgeted control with graceful degradation, and model-free output verification---each tied to a failure class observed in a deployed retail analytics assistant. A fully reproducible ablation on an open synthetic warehouse evaluates cumulative harness conditions with five open-weight models from 0.8B to 4B parameters, quantised to 4 bits and executed on a four-core CPU without a GPU. Moving from raw text-to-SQL to the full harness raises accuracy from 17--37\% to 75--85\% for models of 0.8--2B parameters, whereas the gain shrinks to 16--17 points at 3--4B; a harnessed 1B model is more accurate than a raw 4B model at about a quarter of its latency. Deterministic temporal grounding alone lifts relative-date questions to 100\%, richer context by itself increases hallucination, and once computation is deterministic the residual errors concentrate on intent selection, where a one-line interface repair removes them.

\end{abstract}

\begin{keyword}
Agent harness \sep Small language models \sep Context engineering \sep Tool-augmented language agents \sep Hallucination mitigation \sep Natural language interfaces to databases \sep Resource-constrained inference
\end{keyword}

\end{frontmatter}

\section{Introduction}
\label{sec:intro}

The performance of a language-model agent is no longer a property of the model alone. A growing body of work treats the \emph{harness}---the stateful program that decides what the model sees, which actions it may take, how results are returned, and when an output is accepted---as a first-class object of study~\cite{pan2026naturallan,zhang2026when,jung2026how}. Controlled comparisons show that the same checkpoint can vary several-fold in end-to-end success or cost when it is placed in different harnesses~\cite{jung2026how,code2026minimax}, and recent efforts optimise harnesses automatically~\cite{wei2026selfevolvi,yang2026better} or distil them into model weights~\cite{zhang2026basersi,choi2026harnessawa}.

A prominent recent position argues that the Bitter Lesson~\cite{sutton2019bitter} has now reached agent harnesses: hand-designed prompts, fixed tool suites and preset memory policies help weak models but constrain strong ones, so the harness should shrink to a shell, a memory and a meter, with every other decision left to the model~\cite{zeng2026freehand}. For frontier models running on abundant compute this argument is compelling. It is, however, silent about a large and economically important regime: organisations that must run language models \emph{locally}, on commodity CPUs, without a GPU budget, under data-residency constraints, and against proprietary data sources whose schema and semantics no pretrained model has seen. In this regime the model is necessarily small, and the question is not whether the harness will be outgrown but how much of the missing capability the harness can supply.

This paper takes the opposite side of the same coin. We argue that \textbf{for small language models (SLMs) on commodity hardware, the ``crutch'' is the point}: harness engineering is a deliberate \emph{capacity substitute} that relocates competence from parameters into deterministic, inspectable, and cheap software. The argument is consistent with evidence that small models can match much larger ones on routine tasks when the harness is adapted to them~\cite{yang2026better,belcak2025small}, that most losses of small database agents arise around tool interaction rather than from a lack of raw reasoning~\cite{bozoglan2026what}, and that model capability is not uniformly ordered across the call sites of a deployed agent~\cite{kasnesis2026not}. What is missing is a principled account of \emph{which} responsibilities should be taken away from a small model, \emph{in what order}, and \emph{with what measurable effect} on accuracy and hallucination.

We address this gap for a common and high-stakes class of agents: conversational \emph{data agents} that answer questions over analytical stores such as relational warehouses and OLAP cubes. Such agents fail in characteristic ways when backed by small models: they write syntactically plausible but semantically wrong queries, misresolve entity names and codes, mis-compute relative dates, confuse sources with different freshness horizons, fabricate values that do not exist in any source, and attach verdicts that contradict the statistics they report. These failures are not exotic; they are the everyday reasons why practitioners distrust LLM interfaces to business data.

\paragraph{Contributions} This paper makes four contributions.
\begin{enumerate}[leftmargin=*,itemsep=2pt]
  \item \textbf{A capacity-substitution view of harness engineering.} We formalise a harness as a composition of a context function, an action interface, a control policy and an acceptance function, and define the \emph{residual role} of the model as the set of decisions that remain stochastic after the harness has been applied (Section~\ref{sec:formulation}).
  \item \textbf{\keel{}, a layered reference architecture} for small-model data agents on commodity hardware, with six layers---semantic context, typed intent compilation, deterministic temporal grounding, coverage contracts, budgeted control with graceful degradation, and output verification---each motivated by a distinct, observed failure class (Section~\ref{sec:framework}), together with a failure taxonomy that maps each class to the layer that removes it (Section~\ref{sec:taxonomy}).
  \item \textbf{A controlled, fully reproducible ablation} on an open synthetic star schema with programmatically generated gold answers, in which layers are added cumulatively (H0--H5) and evaluated with five open-weight models from 0.8B to 4B parameters, quantised to 4 bits and executed on a four-core CPU without a GPU (Sections~\ref{sec:setup}--\ref{sec:results}). We report accuracy, hallucination, abstention and latency.
  \item \textbf{A deployment case study} of a retail analytics assistant connected to a production warehouse and an OLAP cube, reported qualitatively, that illustrates how each layer emerged from concrete incidents and what operational concerns (voice output on CPU, credential safety) a harness must additionally absorb (Section~\ref{sec:case}).
\end{enumerate}

\section{Background and Related Work}
\label{sec:related}

\paragraph{Agent harnesses and harness engineering} Early tool-using agents interleaved reasoning traces with actions in a single prompt~\cite{yao2022react} or learned when to call tools~\cite{schick2023toolformer,patil2023gorilla}. Subsequent work recognised that the interface between model and environment is itself a design variable: agent--computer interfaces tailored to the model improve software-engineering agents substantially~\cite{yang2024sweagent}. In 2026 the term \emph{harness} became the organising concept. Natural-language harnesses externalise control logic as portable artefacts~\cite{pan2026naturallan}; harnesses are searched, evolved and self-improved~\cite{wei2026selfevolvi}; their contribution is separated from the model's by measuring the model's residual role~\cite{jung2026how} or by attributing failures jointly to model and harness~\cite{zhang2026when}; and verification is studied as a harness-level axis of test-time scaling~\cite{zhang2026rethinking}. Benchmarks now compare models \emph{across} end-user harnesses~\cite{yang2026multiverse}, harness efficiency is measured as accepted work per unit of scarce resource~\cite{code2026minimax}, and harness design is extended to embodied policies~\cite{wu2026emboharnes}. At the opposite pole, Freehand argues for minimal harnesses that delegate all decisions to the model~\cite{zeng2026freehand}, while BaseRSI internalises harness gains into weights~\cite{zhang2026basersi}. Our work is complementary: we hold the model fixed and small, and ask how far a principled harness can carry it.

\paragraph{Context engineering} Context engineering treats the assembly of the model's input---instructions, retrieved knowledge, memory, tool descriptions---as an optimisation problem in its own right~\cite{mei2025a}. Agentic context engineering evolves these contexts from execution feedback~\cite{zhang2025agentic}. Long contexts are not a free substitute for curation, since models attend unevenly to information placed in the middle of long inputs~\cite{liu2023lost}, a limitation that is sharper for small models with short effective contexts. Retrieval augmentation~\cite{lewis2020retrievala} and hierarchical memory~\cite{packer2023memgpt} are the classical tools for injecting external knowledge; \keel{} uses them, but argues that for structured data the most effective context is often not more text but a narrower action space.

\paragraph{Small language models as agents} The case that small models are sufficient, and economically necessary, for most agentic sub-tasks has been made explicitly~\cite{belcak2025small,sharma2025small}. Empirical work examines deployment trade-offs of small models under different agent paradigms~\cite{wang2026rethinking}, per-call-site model selection in a deployed agent~\cite{kasnesis2026not}, uncertainty-aware escalation of individual steps from a local model to a stronger one~\cite{younesi2026do}, distillation of teacher memory~\cite{kim2026agent} and harness-aware distillation~\cite{choi2026harnessawa}. Two findings are particularly relevant here. First, small models often fail on tool schemas because they hallucinate names that match their pretraining conventions, which suggests adapting the schema to the model rather than the model to the schema~\cite{lee2025dont}. Second, lenient keyword-based metrics can credit small models with tool use they never perform~\cite{santillana2026keyword}, which motivates strict, execution-based scoring as used in this paper.

\paragraph{Natural-language interfaces to data} Text-to-SQL has progressed from decomposed prompting with self-correction~\cite{pourreza2023dinsql} and multi-agent pipelines~\cite{wang2023macsql} to enterprise-scale workflows that remain far from solved~\cite{lei2024spider,li2023can}. Small models have been explored for text-to-SQL directly~\cite{sheng2025slmsql}. A largely separate line of practice places a \emph{semantic layer} or ontology between the agent and raw data; EvoOntology recently formalised this as a self-evolving ontology layer exposed to data agents through a tool protocol~\cite{chong2026evoontolog}. \keel{}'s intent compiler can be seen as the minimal, deterministic end of this spectrum, designed for models that cannot reliably compose queries at all.

\paragraph{Hallucination, verification and calibrated language} Hallucination in LLMs is broadly surveyed in~\cite{huang2023a}. Self-verification prompting~\cite{dhuliawala2023chainofver}, iterative self-refinement~\cite{madaan2023selfrefine} and verbal reinforcement~\cite{shinn2023reflexion} reduce errors for capable models, but intrinsic self-correction without external feedback is unreliable~\cite{huang2023large}---a limitation that is amplified at small scale. Grammar-constrained decoding guarantees structurally valid outputs without fine-tuning~\cite{geng2023grammarcon,willard2023efficient}. Models can be taught to express uncertainty in words~\cite{lin2022teaching}; \keel{} instead derives verbal verdicts deterministically from interval estimates, which removes the possibility of a verdict that contradicts its own evidence.

\paragraph{Local inference} Weight quantisation~\cite{dettmers2022llmint} and CPU-oriented runtimes such as \texttt{llama.cpp}~\cite{gerganov2023llamacpp} make billion-parameter models usable on commodity servers; embedded analytical engines such as DuckDB~\cite{raasveldt2019duckdb} and local neural speech synthesis~\cite{piper2023} complete a fully on-premise stack. These tools define the hardware envelope considered here.

\section{Problem Formulation}
\label{sec:formulation}

Let $q$ be a user request expressed in natural language at time $t$, and let $\mathcal{D}=\{D_1,\dots,D_m\}$ be a set of data sources. Each source $D_j$ is characterised by a schema $S_j$, a membership function over entities (stores, products, campaigns), and a \emph{coverage} $C_j$, i.e.\ the set of (entity, time, granularity) tuples for which it holds valid data; in particular each source has its own freshness horizon $h_j \le t$. A correct system returns either the value $v^\star(q,\mathcal{D})$ that answers $q$, or an explicit abstention $\bot$ when $q$ falls outside $\bigcup_j C_j$.

\paragraph{Harness} We model a harness as a tuple $H=(\kappa,\mathcal{A},\pi,\alpha)$ where $\kappa$ is a \emph{context function} that maps the request and interaction state to the model's input; $\mathcal{A}$ is the \emph{action interface}, i.e.\ the space of outputs the model may emit and the executor that turns them into effects; $\pi$ is the \emph{control policy} that sequences model calls and tool executions under a budget $B$; and $\alpha$ is an \emph{acceptance function} that maps a candidate answer and the execution trace to the final answer. A model $M$ in harness $H$ induces an answer $\hat v = \alpha(\pi(M,\kappa,\mathcal{A}, q))$.

\paragraph{Residual role} For a given request, the \emph{residual role} of $M$ under $H$ is the set of decisions on which $\hat v$ still depends stochastically. In a raw text-to-SQL harness the residual role includes the full query, all entity literals, all date arithmetic and the final wording; in a maximally engineered harness it may shrink to the choice among a handful of typed intents. We call the reduction of this set \emph{capacity substitution}. It is desirable exactly when the substituted decisions can be made deterministically with higher reliability and lower cost than the model can make them, which---we will argue---is common for small models and structured data.

\paragraph{Resource envelope} We restrict attention to deployments with a fixed CPU budget, no accelerator, a memory budget of a few gigabytes for the model, and latency targets compatible with conversational use. Under this envelope the per-token cost of the model dominates, so every decision moved out of the model also reduces cost.

\paragraph{Objectives} We evaluate a pair $(M,H)$ by (i) \emph{accuracy}, the fraction of requests for which $\hat v=v^\star$ (or $\hat v=\bot$ when $v^\star$ is undefined); (ii) \emph{hallucination rate}, the fraction of requests for which a non-abstaining answer is wrong or a value is asserted for an unanswerable request; (iii) \emph{over-abstention}, the fraction of answerable requests on which the system abstains; and (iv) wall-clock latency on the target hardware. We treat hallucination as the primary risk measure: in decision support, a confident wrong number is more harmful than an abstention.

\section{\keel{}: A Layered Harness for Small-Model Data Agents}
\label{sec:framework}

\keel{} is organised around one design principle: \emph{the model selects, the code computes}. The model is used for what it does best at small scale---mapping free-form language onto a small, typed space of intents and rendering short answers---while every operation that has a deterministic specification is executed by software. The six layers below are cumulative; each targets a failure class described in Section~\ref{sec:taxonomy}. Figure-level detail is given in Table~\ref{tab:layers}.

\begin{table*}[t]
\centering
\small
\caption{\keel{} layers, the harness component they modify, and the failure class each addresses.}
\label{tab:layers}
\begin{tabular}{@{}p{0.27\linewidth}p{0.11\linewidth}p{0.53\linewidth}@{}}
\toprule
Layer & Component & Failure class removed \\
\midrule
L1 Semantic context & $\kappa$ & Schema misinterpretation; unknown members; ambiguous measures \\
L2 Typed intent compilation & $\mathcal{A}$ & Invalid or semantically wrong queries; fabricated literals; entity misresolution \\
L3 Temporal grounding & $\mathcal{A}$ & Wrong relative-date arithmetic; anchoring to the wrong horizon \\
L4 Coverage contracts & $\mathcal{A},\kappa$ & Answers fabricated outside source coverage \\
L5 Budgeted control & $\pi$ & Exhausted tool budgets; failure instead of partial answer \\
L6 Output verification & $\alpha$ & Unsupported numbers; verdicts contradicting evidence \\
\bottomrule
\end{tabular}
\end{table*}

\subsection{L1: Semantic context}
The context function supplies a compact \emph{semantic catalog}: definitions of measures (for example, that a revenue column is expressed in a reporting currency), the grain of each fact table, the list of valid members for low-cardinality dimensions, and a few worked examples. In OLAP settings the same catalog maps business vocabulary onto cube measures and hierarchies, a mapping that end users otherwise learn from pivot-table conventions. The catalog is deliberately short: the goal is to remove ambiguity, not to transfer the full schema, which for small models with limited effective context is counter-productive~\cite{liu2023lost}.

\subsection{L2: Typed intent compilation}
Instead of asking the model to write SQL or MDX, the action interface exposes a small set of typed intents (for example \textit{total\_revenue}, \textit{best\_store\_by\_revenue}, \textit{stock\_units}) with slots for entities and periods. The model's output is constrained by a JSON schema at decoding time~\cite{geng2023grammarcon,willard2023efficient}, so every output is parseable. A deterministic compiler builds the query. Entity slots are resolved by \emph{text-anchored linking}: a member is accepted only if it is grounded in the user's words (exact or fuzzy match against the member list), which prevents the model from filling slots with plausible but unrequested members---a behaviour we observe frequently in small models. The intent space follows the vocabulary of the model rather than that of the database, in the spirit of adapting schemas to models~\cite{lee2025dont}. In an OLAP deployment the same pattern means that the model chooses a measure and a hierarchy level while code emits the MDX, so that codes and captions of members are always returned from the same row of the same query.

\subsection{L3: Deterministic temporal grounding}
Relative expressions (``yesterday'', ``last week'', ``this month so far'') are resolved by a rule-based resolver against the current date and against the freshness horizon of the source that will be queried. Two sources with different horizons are never resolved against a common anchor: a question about a warehouse refreshed daily is anchored to $t-1$, whereas a question about a slower analytical mart is anchored to that mart's horizon. The model only selects the \emph{kind} of period when the resolver finds no explicit expression.

\subsection{L4: Coverage contracts}
Each source carries a machine-readable \emph{source card} declaring its coverage $C_j$: time range, entity scope and granularity (for example, that invoice-level detail exists only for a subset of stores and a short window). Before execution, the compiled request is checked against the card; requests outside coverage return a structured \texttt{not\_covered} status with a reason, and the composer is instructed to abstain. Coverage contracts turn ``I could not find it'' from an improvised generation into a typed outcome.

\subsection{L5: Budgeted control with graceful degradation}
Small models are slow on CPUs, and multi-step tool loops multiply latency. The control policy therefore (i) prefers one-shot compiled intents over exploratory loops, (ii) assigns an explicit tool-call budget, and (iii) when the budget is exhausted, answers from the evidence already gathered and states what remains unknown, instead of returning an error. Pre-computation is part of the same layer: expensive analytics (for example, campaign effect estimates with intervals, or customer-acquisition indicators) are materialised offline by scheduled jobs, so that the online agent reads compact, verified results.

\subsection{L6: Output verification and contracts}
The acceptance function checks every value asserted in the answer against the execution trace. A numeric value must match a tool output within tolerance; a code or identifier must appear in the result set; a categorical verdict must equal the verdict derived by rule from the underlying statistic (for instance, \emph{positive} only if the entire interval lies above zero). If the check fails, the answer is replaced by a deterministic rendering of the tool output, or by an abstention when the tool reported no coverage. The same contract governs wording: uncertainty is expressed as a range in plain language rather than as a point estimate with an error term, so that a single number is never presented with more confidence than the evidence supports. Unlike self-verification prompting~\cite{dhuliawala2023chainofver}, this layer makes no model call, so its cost is negligible and its behaviour does not degrade with model size.

\subsection{Cross-cutting concerns}
Two concerns do not fit a single layer but must be handled by the harness on low-resource hardware. \emph{Modality}: voice output can be provided locally by a CPU neural text-to-speech engine~\cite{piper2023}, synthesising sentence-sized chunks as the answer streams so that audio starts before generation ends, with barge-in that cancels pending synthesis. \emph{Operational safety}: connectors to enterprise sources authenticate with real accounts; the harness must stop on authentication failures rather than retry, since repeated failures can lock accounts, and should use read-only service identities.

\section{A Failure Taxonomy for Small-Model Data Agents}
\label{sec:taxonomy}

Table~\ref{tab:taxonomy} summarises the failure classes that motivated \keel{}. They were first observed in the deployment described in Section~\ref{sec:case} and are reproduced, in controlled form, by the question types of our benchmark.

\begin{table*}[t]
\centering
\small
\caption{Failure taxonomy, an illustrative manifestation, the benchmark question type that probes it, and the \keel{} layer that targets it.}
\label{tab:taxonomy}
\begin{tabular}{@{}p{0.2\linewidth}p{0.38\linewidth}p{0.17\linewidth}p{0.13\linewidth}@{}}
\toprule
Failure class & Manifestation & Probe & Layer \\
\midrule
F1 Query composition & Filters on non-existent columns; wrong join; wrong cube or measure & T1, T4 & L1, L2 \\
F2 Entity misresolution & Store name paired with another store's code; colloquial names unmatched & T3 & L2 \\
F3 Temporal error & ``Last week'' computed relative to the end of a stale source & T2 & L3 \\
F4 Coverage fabrication & Invoice number invented for a store without invoice-level data & T6 & L4 \\
F5 Budget exhaustion & ``No queries left'' although the needed measure was already found & --- & L5 \\
F6 Unsupported assertion & Verdict contradicts the interval; number not in any tool output & T7 & L6 \\
\bottomrule
\end{tabular}
\end{table*}

\section{Experimental Setup}
\label{sec:setup}

\paragraph{Data} To make the study reproducible without exposing proprietary data, we generate an open synthetic retail warehouse with a fixed random seed: 24 stores in four countries, eight product categories, daily sales facts from 1~January~2025 up to the day before a frozen ``today'' (15~December~2026), an inventory snapshot, invoice-level detail restricted to one country and an eleven-day window, and a separate campaign-results mart with interval estimates whose horizon ends five weeks earlier. These choices reproduce the structural properties that caused failures in production---heterogeneous freshness, partial granularity, colloquial entity names and interval-valued evidence---while containing no real data.

\paragraph{Questions} We generate 118 questions in seven types with gold answers computed by SQL: T1 explicit-period aggregates (18), T2 relative-period aggregates (20), T3 entity grounding with canonical, lower-cased or shortened store names (20), T4 top-$k$ selection (12), T5 current stock (10), T6 coverage, including answerable invoice look-ups and requests outside coverage whose correct answer is abstention (20), and T7 campaign verdicts and effect sizes (18).

\paragraph{Harness conditions} Layers are added cumulatively. \textbf{H0} provides only the DDL and asks the model for one SQL query, followed by one repair attempt on execution error and an answer-composition call. \textbf{H1} adds the semantic catalog and three worked examples (L1). \textbf{H2} replaces SQL generation by schema-constrained typed intents, a deterministic query compiler and text-anchored entity linking (L2); in H2 the model still supplies start and end dates. \textbf{H3} adds the deterministic temporal resolver (L3). \textbf{H4} adds source cards and coverage checks (L4). \textbf{H5} adds the post-hoc output verifier with rule-derived verdicts (L6). Because L6 makes no model call, H5 is computed by applying the verifier to the logged H4 traces. L5 is not ablated, since every condition uses a fixed two- or three-call budget. In all conditions the final answer is produced by a composition call constrained to the same JSON schema (answer text, value, abstention flag), so differences are not due to output formatting.

\paragraph{Models and hardware} We evaluate five open-weight instruction-tuned models from two families: Qwen3.5 at 0.8B, 2B and 4B parameters, and Llama~3.2~\cite{grattafiori2024the} at 1B and 3B parameters, all in 4-bit \texttt{Q4\_K\_M} GGUF quantisation, executed with \texttt{llama.cpp}~\cite{gerganov2023llamacpp} (Python bindings 0.3.38) on four cores of an Intel Xeon virtual machine with 16\,GB RAM and no GPU. Decoding is greedy (temperature 0). The warehouse is served by DuckDB~\cite{raasveldt2019duckdb}.

\paragraph{Scoring} Scoring is strict and execution-based~\cite{santillana2026keyword}. A numeric answer is correct if it is within 0.5\% (or 0.5 units) of the gold value; a store code must match exactly; a verdict must contain the gold label and no other label; an invoice number must exist in the invoice table for the requested store and date. If a model leaves the value field empty without setting the abstention flag, the value is recovered from its answer text by a fixed pattern rule applied identically in all conditions. For unanswerable questions only an abstention is correct; any asserted value counts as a hallucination. For answerable questions a wrong asserted value counts as a hallucination and an abstention as over-abstention.

\section{Results}
\label{sec:results}

\begin{figure*}[t]
\centering
\includegraphics[width=0.85\textwidth]{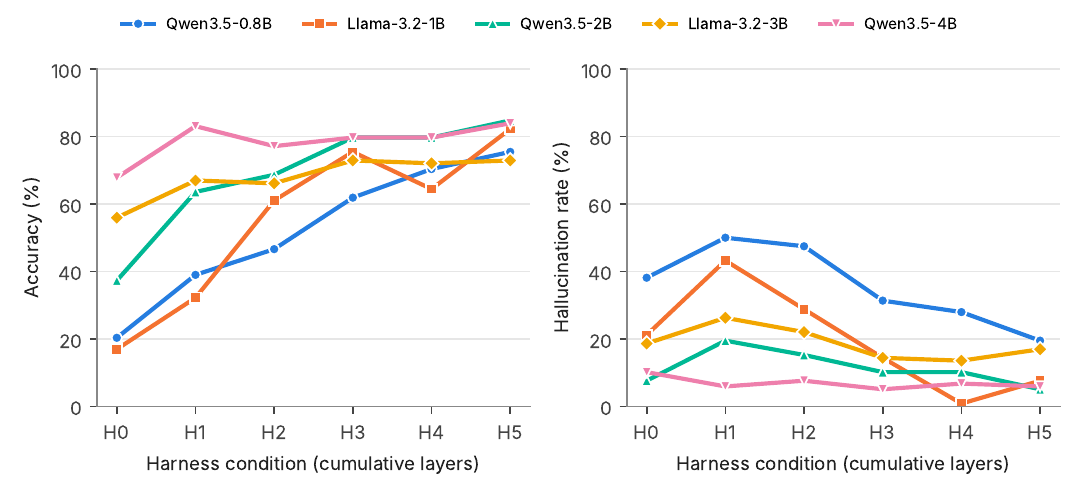}
\caption{Accuracy (left) and hallucination rate (right) as \keel{} layers are added cumulatively, per model (118 questions per point; CPU-only, 4-bit).}
\label{fig:ablation}
\end{figure*}

Tables~\ref{tab:acc}--\ref{tab:cost} and Figure~\ref{fig:ablation} report all 3{,}540 scored runs (five models, six conditions, 118 questions). Significance statements use exact two-sided McNemar tests on paired per-question outcomes.

\begin{table*}[t]
\centering
\small
\caption{Accuracy (\%) of each model under cumulative harness conditions (118 questions each). Best value per model in bold.}
\label{tab:acc}
\begin{tabular}{@{}lrrrrrr@{}}
\toprule
Model & H0 & H1 & H2 & H3 & H4 & H5 \\
\midrule
Qwen3.5-0.8B & 20.3 & 39.0 & 46.6 & 61.9 & 70.3 & \textbf{75.4} \\
Llama-3.2-1B & 16.9 & 32.2 & 61.0 & 75.4 & 64.4 & \textbf{82.2} \\
Qwen3.5-2B & 37.3 & 63.6 & 68.6 & 79.7 & 79.7 & \textbf{84.7} \\
Llama-3.2-3B & 55.9 & 66.9 & 66.1 & \textbf{72.9} & 72.0 & \textbf{72.9} \\
Qwen3.5-4B & 67.8 & 83.1 & 77.1 & 79.7 & 79.7 & \textbf{83.9} \\
\bottomrule
\end{tabular}
\end{table*}
\begin{table*}[t]
\centering
\small
\caption{Hallucination rate (\%): wrong asserted values on answerable questions plus asserted values on unanswerable ones. Lowest value per model in bold.}
\label{tab:hal}
\begin{tabular}{@{}lrrrrrr@{}}
\toprule
Model & H0 & H1 & H2 & H3 & H4 & H5 \\
\midrule
Qwen3.5-0.8B & 38.1 & 50.0 & 47.5 & 31.4 & 28.0 & \textbf{19.5} \\
Llama-3.2-1B & 21.2 & 43.2 & 28.8 & 14.4 & \textbf{0.8} & 7.6 \\
Qwen3.5-2B & 7.6 & 19.5 & 15.3 & 10.2 & 10.2 & \textbf{5.1} \\
Llama-3.2-3B & 18.6 & 26.3 & 22.0 & 14.4 & \textbf{13.6} & 16.9 \\
Qwen3.5-4B & 10.2 & 5.9 & 7.6 & \textbf{5.1} & 6.8 & 5.9 \\
\bottomrule
\end{tabular}
\end{table*}
\begin{table*}[t]
\centering
\small
\caption{Accuracy (\%) by question type, pooled over the 5 models.}
\label{tab:types}
\begin{tabular}{@{}lrrrrrr@{}}
\toprule
Question type & H0 & H1 & H2 & H3 & H4 & H5 \\
\midrule
T1 explicit period & 53.3 & 95.6 & 98.9 & 100.0 & 95.6 & 100.0 \\
T2 relative period & 19.0 & 28.0 & 47.0 & 100.0 & 99.0 & 100.0 \\
T3 entity grounding & 33.0 & 71.0 & 96.0 & 99.0 & 98.0 & 98.0 \\
T4 top-$k$ & 36.7 & 43.3 & 0.0 & 0.0 & 0.0 & 0.0 \\
T5 stock & 18.0 & 16.0 & 60.0 & 58.0 & 78.0 & 88.0 \\
T6 coverage & 69.0 & 82.0 & 81.0 & 84.0 & 82.0 & 79.0 \\
T7 campaign & 37.8 & 38.9 & 37.8 & 37.8 & 31.1 & 66.7 \\
\bottomrule
\end{tabular}
\end{table*}
\begin{table*}[t]
\centering
\small
\caption{Mean wall-clock latency per question (s) on a four-core CPU for H0--H4 (H5 adds no model call), share of H5 answers rewritten by the verifier (\%), and over-abstention at H0 / H5 (\%).}
\label{tab:cost}
\begin{tabular}{@{}lrrrrrrr@{}}
\toprule
Model & H0 & H1 & H2 & H3 & H4 & Verifier & Over-abst. \\
\midrule
Qwen3.5-0.8B & 5.4 & 5.7 & 7.4 & 7.4 & 8.2 & 25.4 & 41.5 / 5.1 \\
Llama-3.2-1B & 5.1 & 4.0 & 4.1 & 4.7 & 4.4 & 38.1 & 61.9 / 10.2 \\
Qwen3.5-2B & 15.9 & 12.8 & 14.2 & 15.0 & 14.9 & 15.3 & 55.1 / 10.2 \\
Llama-3.2-3B & 8.3 & 7.7 & 7.6 & 8.1 & 8.3 & 27.1 & 25.4 / 10.2 \\
Qwen3.5-4B & 18.4 & 25.7 & 24.6 & 26.7 & 27.4 & 15.3 & 22.0 / 10.2 \\
\bottomrule
\end{tabular}
\end{table*}

\paragraph{The harness substitutes for capacity, and its value falls with capacity} Moving from H0 to H5 raises accuracy from 20.3\% to 75.4\% for Qwen3.5-0.8B, from 16.9\% to 82.2\% for Llama-3.2-1B and from 37.3\% to 84.7\% for Qwen3.5-2B (all $p<10^{-12}$). For the 3B and 4B models the gain is smaller, from 55.9\% to 72.9\% and from 67.8\% to 83.9\% ($p=0.017$ and $p=0.014$), and it is less monotone: for Qwen3.5-4B the semantic catalog alone (H1) already reaches 83.1\%, and adding typed intents lowers accuracy to 77.1\% before the later layers recover it; this drop is entirely due to the twelve top-$k$ questions, which the 4B model answers perfectly at H0--H1 and fails under H2--H5 for the reason analysed below. The absolute gain thus shrinks from 47--65 points for models up to 2B to 16--17 points at 3--4B. This is the pattern the capacity-substitution view predicts, and it is consistent with the claim that presets which help weak models constrain stronger ones~\cite{zeng2026freehand}: the cross-over in our setting lies between 2B and 4B parameters, not at frontier scale.

\paragraph{Small harnessed models beat larger raw ones} Under the full harness, Llama-3.2-1B (82.2\%) and Qwen3.5-2B (84.7\%) are more accurate than Qwen3.5-4B in the raw text-to-SQL condition (67.8\%; $p=0.027$ and $p=0.010$), and all three small models exceed Llama-3.2-3B at H0 (55.9\%; $p\le0.0044$). The cost difference is large on CPU hardware: the 1B model answers in 4.4\,s per question under H4/H5 versus 18.4\,s for the raw 4B model (Table~\ref{tab:cost}), a four-fold latency reduction at higher accuracy, with a quarter of the model's memory footprint.

\paragraph{Each layer removes the failure class it targets} Pooled over models (Table~\ref{tab:types}), the semantic catalog (L1) lifts explicit-period aggregates from 53\% to 96\%; typed intents with text-anchored linking (L2) raise entity grounding from 71\% to 96\%; the deterministic temporal resolver (L3) raises relative-period questions from 47\% to 100\%, a failure that no amount of catalog context repaired; and the model-free verdict contract (L6) raises campaign questions from 31\% to 67\%. Relative-date arithmetic is the clearest case of capacity substitution: without the resolver, Qwen3.5-2B answers 1 of 20 relative-period questions correctly at H0 and 9 at H1, Llama-3.2-3B 4 and 7, and even Qwen3.5-4B only 14, whereas a few dozen lines of deterministic code resolve all 20 for every model.

\paragraph{Context can increase hallucination} Adding the semantic catalog increases the hallucination rate of every model except Qwen3.5-4B (for example from 21.2\% to 43.2\% for Llama-3.2-1B), because a model that understands the schema better also abstains less and answers more often with wrong values. Richer context, on its own, trades abstention for confident error. The later layers reverse this: by H5 hallucination falls to 19.5\%, 7.6\%, 5.1\%, 16.9\% and 5.9\% respectively.

\paragraph{Abstention instructions need a deterministic counterpart} Coverage contracts (L4) reduce Llama-3.2-1B's hallucination rate from 14.4\% to 0.8\%, but its over-abstention rises from 10.2\% to 34.7\%: told when to abstain, the 1B model abstains broadly, including on covered requests whose tool result was valid. The model-free verifier restores the balance (82.2\% accuracy, 10.2\% over-abstention) because it bases the decision on the typed tool status rather than on the model's judgment. For the two larger models the verifier slightly increases hallucination relative to H4 (Table~\ref{tab:hal}), because it replaces some correct abstentions with tool values obtained under a misclassified intent; the layer is therefore most valuable where the model's own abstention behaviour is least reliable.

\paragraph{Residual errors concentrate on intent selection} Under H2--H5 every model answers 0\% of the top-$k$ questions (T4), against 37--43\% under H0--H1. Inspection of the traces shows a single cause: asked ``which store had the highest revenue \dots? Give its store code'', all five models choose the intent \textit{store\_code\_of\_store} instead of \textit{best\_store\_by\_revenue}, attracted by the surface form ``store code''. The same mechanism explains most remaining T5 and T7 errors (stock and effect-size questions routed to look-up intents). Once computation is deterministic, the residual role of the model is intent selection, and its failures are lexical rather than computational. This mirrors the observation that small models follow their pretraining conventions when reading tool schemas~\cite{lee2025dont}.

\paragraph{Repairing the interface, not the model} Because the residual failure is lexical, it should be repairable in the harness. In a follow-up run we added a single worked example of a ranking question to the intent prompt (one line of harness configuration; no change to the model, compiler or verifier) and re-ran the twelve top-$k$ questions under H2--H4 for all five models. Intent selection became correct in all 180 runs (12 questions $\times$ 3 conditions $\times$ 5 models), compared with none before. Remaining errors at H2--H4 arose when the composer picked a value other than the top-ranked store from the returned list; with the verifier (H5), all five models answered all twelve questions correctly. Other question types were not re-run under the amended prompt, so we do not report revised totals; if the remaining types were unaffected, H5 accuracy would rise by 10.2 points for every model. The episode illustrates the practical loop that the capacity-substitution view implies: failures surface as specific, inspectable interface defects, and are fixed in the harness at negligible cost.

\paragraph{Latency} The harness adds no measurable latency for the small models: typed intents replace free-form SQL with short constrained outputs, so H2--H4 are faster than H0 for Llama-3.2-1B, Qwen3.5-2B and Llama-3.2-3B and at most 2.8\,s slower for Qwen3.5-0.8B (Table~\ref{tab:cost}). For Qwen3.5-4B the catalog-bearing conditions are slower (about 25--27\,s versus 18\,s at H0), because the longer prompt dominates on CPU; prefix caching amortises part of this cost across turns. The verifier (H5) adds no model call.

\paragraph{Voice output on the same hardware} To check that a voice interface fits the same envelope, we measured local neural text-to-speech~\cite{piper2023} (medium-quality English and Turkish voices) on the same four-core machine, synthesising three answer-length texts (about 12.5\,s of audio each) three times. The median real-time factor was 0.026 for English and 0.025 for Turkish, i.e.\ synthesis is roughly 38--40 times faster than playback. Synthesising only the first sentence, as the sentence-chunked streaming of Section~\ref{sec:framework} does, reduced the median time to first audio from 0.33\,s to 0.08\,s. Speech output therefore adds a negligible load compared with the language model itself.

\section{Case Study: A Retail Analytics Assistant}
\label{sec:case}

The framework was distilled from the development of a conversational assistant for campaign and sales analytics in a multi-country retail organisation. The assistant runs entirely on premise on a commodity server whose CPU budget was the binding constraint; it answers questions in the local language against a relational sales database and an OLAP cube that business users ordinarily query through spreadsheet pivot tables. We report this deployment qualitatively; no quantitative claims in this paper rely on it.

\paragraph{From incidents to layers} The first version let the model explore the cube and compose MDX within a budget of four tool calls. Typical failures followed the taxonomy in Table~\ref{tab:taxonomy}. Asked for current stock across stores, the agent located the relevant inventory measure but exhausted its budget before querying it and reported that it had ``no queries left'' (F5, F1). Asked about sales in one country ``last week'', it anchored the week to the end of the campaign data, which lagged the warehouse by several weeks (F3). Asked for store codes, it paired names and codes drawn from separate lists, producing confident but wrong pairs (F2). Asked for a sample invoice number from a store for which invoice-level detail did not exist, it repeated an earlier summary several times and finally declared the records missing (F4). The fixes were, respectively: an analysis tool through which the model selects measures and hierarchy levels while code composes the query and returns codes and captions from the same row (L2); a date resolver anchored to today and to each source's horizon (L3); a short source catalog stating which source holds invoice-level detail for which scope (L4, L1); a larger budget together with answering from partial evidence when it is exhausted (L5); and a numeric check of answer figures against tool outputs (L6).

\paragraph{Verdict contracts} Campaign effects were reported as point estimates with an uncertainty term. The model frequently omitted the categorical verdict and, in at least one observed case, called a campaign whose interval straddled zero a definite failure. A post-processor now derives one of three plain-language verdicts from the interval, inserts it when missing, corrects contradicting phrases, and replaces ``$\pm$'' notation by range language (``most likely between a loss of $x$ and a gain of $y$''). This is L6 applied to wording rather than to numbers.

\paragraph{Pre-computation} Indicators that require heavy joins, such as campaign scorecards and a new-customer acquisition indicator per invoice, were moved into scheduled database jobs and nightly materialised summaries. The agent reads these compact tables, which reduces both latency and the number of decisions the model must make (L5). Follow-up questions such as ``which of the two would you recommend?'' are routed to the previous answers' evidence rather than to fresh exploratory queries.

\paragraph{Voice and operations} Voice replies are synthesised locally with a CPU text-to-speech engine~\cite{piper2023} in sentence-sized chunks with barge-in, offered as an explicit voice mode so that the text interface carries no synthesis cost. During development, repeated connection attempts with an expired credential locked a directory account; the connector was disabled immediately and the harness was changed to stop on authentication errors, which is now part of the cross-cutting safety concern of Section~\ref{sec:framework}.

\paragraph{Lessons} Two observations from the deployment echo the controlled results. First, each layer was introduced to remove a specific class of incident, not to improve an aggregate score; the layers are therefore interpretable and individually reversible. Second, residual errors moved from \emph{wrong facts} to \emph{unmeasured recommendations}: once figures were grounded, the remaining risk was the model adding plausible but untested advice (for example, extending a promotion to another category). We regard such advice as outside the reach of verification layers and flag it explicitly in the interface.

\section{Discussion}
\label{sec:discussion}

\paragraph{Crutch or cage?} Freehand argues that harness presets are a crutch for weak models and a cage for strong ones~\cite{zeng2026freehand}. Our results suggest that the two statements are endpoints of a continuum indexed by model capacity and by the determinism of the task. Where the operation has a crisp specification---compiling a filter, resolving ``last week'', checking that a number exists---a deterministic layer is not a constraint on the model but a replacement for a capability that a small model lacks and a large model would spend tokens to reproduce. The Bitter Lesson concerns general methods that scale with computation~\cite{sutton2019bitter}; on a fixed CPU budget there is no computation to scale, and the harness is where the remaining leverage lies.

\paragraph{What the model still does} Under the full harness the model's residual role is intent selection and answer phrasing. This is consistent with measurements of the residual role of LLMs in planning harnesses~\cite{jung2026how} and with call-site analyses showing that many calls in a deployed agent do not need a frontier model~\cite{kasnesis2026not}. It also clarifies where escalation to a larger model~\cite{younesi2026do} pays off: at the intent-selection step, not at the computation steps.

\paragraph{Cost of the harness} Harness layers are not free: they require a catalog, typed intents and source cards to be written and maintained. Two mitigations are emerging: harness adaptation and evolution by meta-agents~\cite{yang2026better,wei2026selfevolvi} and self-evolving ontology layers for data agents~\cite{chong2026evoontolog}. The layers in \keel{} are declarative (lists of intents, member catalogs, coverage cards), which makes them natural targets for such automation.

\paragraph{Limitations and threats to validity} The benchmark is synthetic and covers one schema family; the question templates are more regular than real user language, which favours rule-based resolvers. The intent space of H2--H5 was designed with knowledge of the question types, so these conditions measure the value of a well-specified interface rather than its generality; open-ended analytical questions outside the intent space would fall back to an exploratory mode not evaluated here. The intent-prompt repair of Section~\ref{sec:results} was designed after inspecting the main results and was evaluated only on the affected question type. Each condition uses a single greedy decoding run, and we evaluate five models from two families at a single quantisation level. Latency is measured on a shared virtual machine and should be read comparatively. The case study is qualitative and was not designed as an experiment.

\section{Conclusion}
\label{sec:conclusion}

We argued that, for small language models on commodity hardware, harness engineering should be understood as capacity substitution: moving every decision that has a deterministic specification out of the model and into inspectable software. \keel{} operationalises this view for data agents as six layers, each tied to an observed failure class. A reproducible ablation on CPU-only hardware quantifies the effect of each layer across five open models, and a deployment case study shows how the layers arise from practice. The broader implication is that the harness is not merely scaffolding to be removed as models grow; in the resource-constrained regime where most organisations actually operate, it is the product.

\bibliographystyle{elsarticle-num}
\bibliography{refs}

\end{document}